\pdfoutput=1
\documentclass{appolb}
\usepackage{graphicx}
\usepackage{amsmath,amssymb}
\usepackage{booktabs}
\newcommand{\as}{\alpha_s}
\newcommand{\asmz}{\alpha_s(m_Z)}
\newcommand{\Lqcd}{\Lambda_{\rm QCD}}
\newcommand{\rd}{\mathrm{d}}

\begin{document}

\title{Strong Coupling from Effective Field Theory\\ and High-Energy Processes%
\thanks{Presented at the XVII Conference on Quark Confinement and the Hadron
Spectrum (QCHS 2026), Wroc{\l}aw, Poland, 27 June -- 4 July 2026.}%
}
\author{Vicent Mateu
\address{Departamento de F\'isica Fundamental e IUFFyM,\\
Universidad de Salamanca, E-37008 Salamanca, Spain}
}
\maketitle

\begin{abstract}
We review determinations of the strong coupling from $e^+e^-$
event-shape distributions measured at LEP and other colliders, using
theoretical predictions based on Soft-Collinear Effective Theory that
combine fixed-order results, resummation of large logarithms, and a
field-theoretical treatment of hadronization corrections free from the
leading renormalon ambiguity. After discussing the status of the fits
carried out between 2010 and 2015, which yielded values of the coupling
smaller than the world average and were later removed from the Particle
Data Group compilation, we present two recent updated analyses. A thrust fit
restricted to the dijet region, which includes a conservative assessment of
three-jet power corrections and other sources of uncertainty, confirms the
low value. A fit to the heavy jet mass distribution, made possible by the
combined resummation of dijet and Sudakov-shoulder logarithms, gives
consistent results. We conclude with a brief comparison to recent lattice QCD
determinations from the static energy and an outlook on fits to reanalyzed
LEP data.
\end{abstract}

\section{Introduction}

The strong coupling $\as$ is the only free parameter of QCD at high
energies, the expansion parameter of all its perturbative series, sets the
scale of confinement, and is a crucial input for collider predictions. Yet it
is the least precisely known gauge coupling: it is not an observable, and can
only be determined indirectly from quantities sensitive to it, whose
predictions may be slowly convergent, sensitive to hadronization, or most
commonly both, since QCD is inherently a multiscale problem. The current
world average quoted by the Particle Data Group (PDG) is $\asmz = 0.1180 \pm
0.0009$~\cite{ParticleDataGroup:2026mpi}.

At high energies the sensitivity to $\as$ is reduced by
renormalization-group evolution, and enhancing it usually brings in more
sensitivity to hadronization. High energy does not mean purely perturbative
physics nor a single scale: since $\Lqcd$ is always present, nonperturbative
effects enter every process: through collinear or transverse-momentum-dependent
parton distributions (PDFs or TMDs) at the LHC and in DIS, fragmentation functions in SIDIS, a local operator product expansion
(OPE) in hadronic $\tau$ decays, or a non-local OPE (a shape function) in
$e^+e^-$ event shapes.

I focus on $e^+e^-$ event shapes: there is no initial-state hadronic
contamination, perturbative predictions are very precise, hadronization can
be described from first principles within effective field theory (EFT), and
precise LEP data exist, with reanalyses of archived data under way~\cite{Electron-PositronAlliance:2025hze,
Electron-PositronAlliance:2025nbl,Zhang:2025nlf}. I will mostly discuss
thrust~\cite{Benitez:2024nav} and heavy jet mass (HJM)~\cite{Benitez:2025vsp}.

An approximate QFT prediction which is systematically improvable (more
loops, higher-dimension operators, first-principles nonperturbative
corrections) and whose truncation uncertainties are properly estimated is
not a model: the EFT framework reviewed here has these properties.

\section{Event shapes: thrust and heavy jet mass}

Thrust is defined as
\begin{equation}
\tau = 1 - T = 1-\max_{\hat n}\frac{\sum_i |\vec p_i\cdot \hat n|}{\sum_i |\vec p_i|}\,,
\end{equation}
where the unit vector that maximizes the sum defines the thrust axis
$\hat n$. The plane orthogonal to $\hat n$ divides each event into two
hemispheres, and the heavy jet mass is defined as
\begin{equation}
\rho = \frac{1}{Q^2}\max\bigl(M_L^2, M_R^2\bigr)\,,
\end{equation}
with $M_{L,R}$ the hemisphere invariant masses and $Q$ the c.m.\ energy.
Both are infrared and collinear safe and vanish for two back-to-back
partons. They are more sensitive to $\as$ than inclusive quantities, but
also to hadronization.

When kinematics forces the events to have a dijet structure, $\tau,\rho\ll
1$, three perturbative scales emerge: the hard $\mu_H\sim Q$, jet
$\mu_J\sim Q\sqrt{\tau}$ and soft $\mu_S\sim Q\tau$ scales. The soft scale
must remain larger than $\Lqcd$ for perturbation theory to apply. The
hierarchy $\mu_H\gg\mu_J\gg\mu_S$ gives rise to large logarithms,
$\as\log^2\tau\sim 1$, in the peak and tail of the distribution, that must be resummed to all orders in perturbation theory. Soft-Collinear Effective Theory
(SCET)~\cite{Bauer:2000yr,Bauer:2001yt} factorizes the cross section into
hard, jet, and soft functions, resums logarithms through renormalization-group
evolution, and encodes soft hadronization in a shape function.

\begin{figure}[t]
\centerline{%
\includegraphics[height=0.3\textwidth]{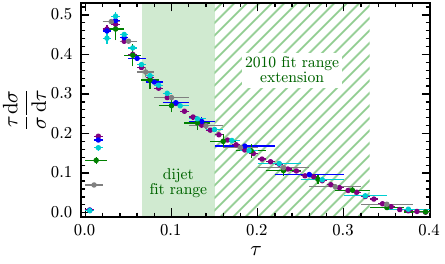}\hfill
\includegraphics[height=0.3\textwidth]{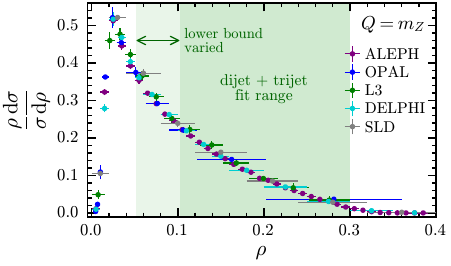}}
\caption{Thrust (left) and HJM (right) distributions measured at $Q=m_Z$.
The shaded bands indicate the fit regions: strictly dijet for thrust
(smaller than in 2010), up to the trijet region for HJM.}
\label{fig:regions}
\end{figure}

\section{Theoretical framework}

Before SCET only NLL resummation was available~\cite{Catani:1992ua}. Between
2008 and 2015 the description of event shapes was boosted:
$\mathcal{O}(\as^3)$ fixed-order results became
available~\cite{Gehrmann-DeRidder:2014hxk}, resummation was carried out at
N$^3$LL~\cite{Becher:2008cf,Abbate:2010xh}, and the field-theoretical
treatment of dijet power corrections~\cite{Korchemsky:1999kt,Lee:2006nr} was
combined with the subtraction of the soft-function
renormalon~\cite{Hoang:2007vb}.

The hadronic cross section is written as a convolution of the partonic
distribution with a nonperturbative shape function,
\begin{equation}\label{eq:fact}
\frac{\rd\sigma}{\rd\tau} = \int \rd k\, \frac{\rd\hat\sigma}{\rd\tau}\Bigl(\tau-\frac{k}{Q}\Bigr) F_\tau(k-2\bar\Delta)\,,
\qquad
\frac{\rd\hat\sigma}{\rd\tau} = \frac{\rd\hat\sigma_{\rm s}}{\rd\tau} + \frac{\rd\hat\sigma_{\rm ns}}{\rd\tau}\,,
\end{equation}
where $\rd\hat\sigma_{\rm s}\propto H\times J\otimes J\otimes S$ is the
singular (dijet) term and the non-singular one is obtained from fixed-order
results. Profile functions~\cite{Ligeti:2008ac} interpolate between canonical
scales in the peak and tail and $\mu\sim Q$ in the far tail. In the tail, the
OPE of the shape function shifts the distribution, $\tau\to\tau-2\Omega_1/Q$,
with $\Omega_1$ a vacuum matrix element of soft Wilson lines, while the gap
$\bar\Delta$ absorbs the leading renormalon, such that
$\Omega_1^R(R,\mu_S)$ is renormalon free~\cite{Hoang:2007vb}. For massless
hadrons the leading power corrections of thrust and HJM would be related,
$\Omega_1^\tau = 2\Omega_1^\rho$, but hadron masses place them in different
universality classes, so they must be fitted
independently~\cite{Mateu:2012nk,Hoang:2025uaa}.

Fits use the minimal-overlap model for experimental systematics and, in
recent analyses, a theory covariance matrix from a flat random scan of the
profile-function parameters.

\section{Early fits and the PDG}

Global fits to thrust~\cite{Abbate:2010xh} and
C-parameter~\cite{Hoang:2015hka} data were very precise, but gave values
uncomfortably small compared to the world average: in pure QCD, that is
without QED and bottom-mass corrections (which together lower the thrust
result by $0.0005$), \mbox{$\asmz = 0.1140\pm 0.0010$} and \mbox{$0.1123 \pm 0.0015$},
respectively. Fits to moments~\cite{Abbate:2012jh} and
dispersive-model analyses~\cite{Gehrmann:2012sc} found similar values, later
confirmed in Ref.~\cite{Bell:2023dqs} (see also Ref.~\cite{Becher:2008cf}). For HJM, results consistent
with thrust remained elusive~\cite{Chien:2010kc}. This has raised a
controversy, partly due to the size of power corrections in the three-jet
region predicted by model calculations~\cite{Caola:2021kzt,Caola:2022vea}.
The latest
editions of the PDG removed the three event-shape extractions of
Refs.~\cite{Abbate:2010xh,Gehrmann:2012sc,Hoang:2015hka} from the average,
and the current edition~\cite{ParticleDataGroup:2026mpi} considers it
premature to include the recent ones discussed below. A community effort on both the
theory and the data side is necessary, and has already
started~\cite{Badea:2026ntr}.

\section{Updated thrust fits}

\begin{table}[t]
\centering
\begin{tabular}{lccc}
\toprule
 & $\delta\asmz$ & $\delta\Omega_1^R$ [GeV] & in 2010 \\
\midrule
Experiment & 0.0003 & 0.010 & \checkmark \\
$\Omega_1/\as$ & 0.0007 & 0.026 & \checkmark \\
\textbf{Total experiment + $\boldsymbol{\Omega_1/\as}$} & \textbf{0.0008} & \textbf{0.028} & \checkmark \\
\midrule
$\Omega_2$ hadronization & 0.0002 & 0.013 & \checkmark \\
Three-jet hadronization & 0.0002 & 0.010 & \\
Subleading power dijet & 0.0002 & 0.004 & \\
\textbf{Total subleading hadronization} & \textbf{0.0003} & \textbf{0.017} & \\
\midrule
Perturbative & \textbf{0.0008} & \textbf{0.037} & \checkmark \\
\midrule
\textbf{Total} & \textbf{0.0012} & \textbf{0.049} & \\
\bottomrule
\end{tabular}
\caption{Error budget of the updated thrust fit of Ref.~\cite{Benitez:2024nav}.
The last column indicates which sources were already included in the 2010
analysis~\cite{Abbate:2010xh}.}
\label{tab:budget}
\end{table}

\begin{figure}[t]
\centerline{%
\includegraphics[height=0.485\textwidth]{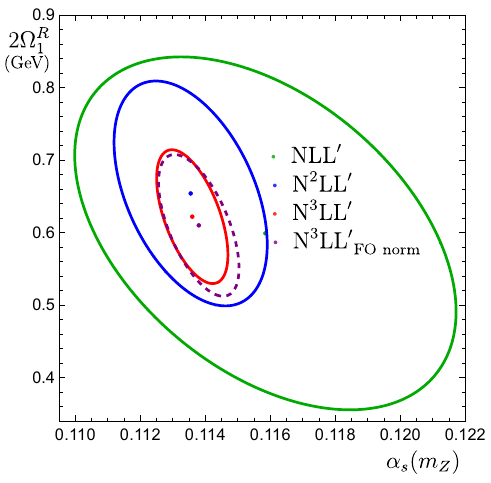}\hfill
\includegraphics[height=0.485\textwidth]{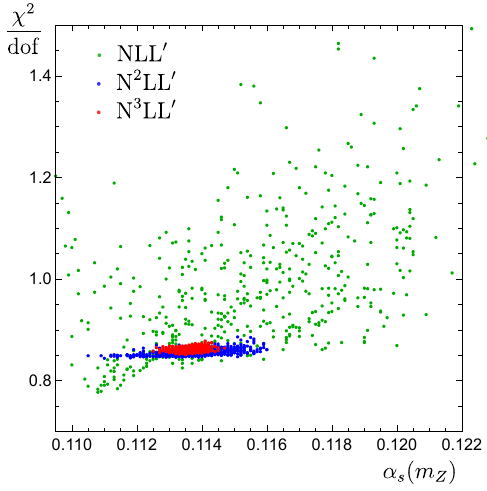}}
\caption{Updated thrust fit~\cite{Benitez:2024nav}. Left: $39\%$ CL
ellipses (experimental and theoretical uncertainties) in the
$\asmz$--$2\Omega_1^R$ plane at NLL$'$, N$^2$LL$'$ and N$^3$LL$'$. Right:
$\chi^2/{\rm dof}$ against the best-fit $\asmz$ for each profile-function
set of the random scan.}
\label{fig:thrust}
\end{figure}

The updated thrust fit~\cite{Benitez:2024nav}, carried out in pure QCD,
restricts the fit to the dijet region, $6\,{\rm GeV}/Q\le\tau\le 0.15$
(Fig.~\ref{fig:regions}), where Eq.~\eqref{eq:fact} and its OPE are valid. It
also estimates the uncertainty from deviations from the dijet treatment of
power corrections, using a conservative modeling of three-jet power
corrections~\cite{Caola:2021kzt,Caola:2022vea}, which turns out to be flat in
the fit region and subleading. Finally, it assesses further sources of
uncertainty: renormalon subtraction scheme, a second power correction
$\Omega_2$, and power corrections in the non-singular cross section. It also
includes the recently computed three-loop jet~\cite{Bruser:2018rad} and
soft~\cite{Baranowski:2024vxg} constants, the four-loop
cusp~\cite{Henn:2019swt}, and a much improved $\mathcal{O}(\as^3)$
non-singular distribution from CoLoRFulNNLO~\cite{DelDuca:2016ily}. The final result is
\begin{equation}
\asmz = 0.1136 \pm 0.0012\,,~~ \Omega_1^R = 0.311\pm 0.049\,{\rm GeV}\,,
~~ \chi^2/{\rm dof} = 0.86\,.
\end{equation}
with the error budget in Table~\ref{tab:budget}, in excellent agreement with
2010: the new uncertainties are small. Dijet resummation is crucial for good
convergence (Fig.~\ref{fig:thrust}), and the result is insensitive to the
fit range only with resummation.

\section{Heavy jet mass fits}

HJM has an additional difficulty: while thrust has only a right Sudakov
shoulder at the three-parton threshold $\rho=1/3$, HJM has both a left and a
right one, and the left shoulder logarithms affect the fit
region~\cite{Bhattacharya:2022dtm}. They have been resummed at
NNLL~\cite{Bhattacharya:2023qet} through a factorized expression including one
soft and three jet functions: \mbox{$\rd\sigma_{\rm sh}^{\rm pert} = H_{\rm
sh}\times J_1\times J_2\times J_3 \otimes S_{1,2,3}$}.

\begin{figure}[t]
\centerline{%
\includegraphics[height=0.309\textwidth]{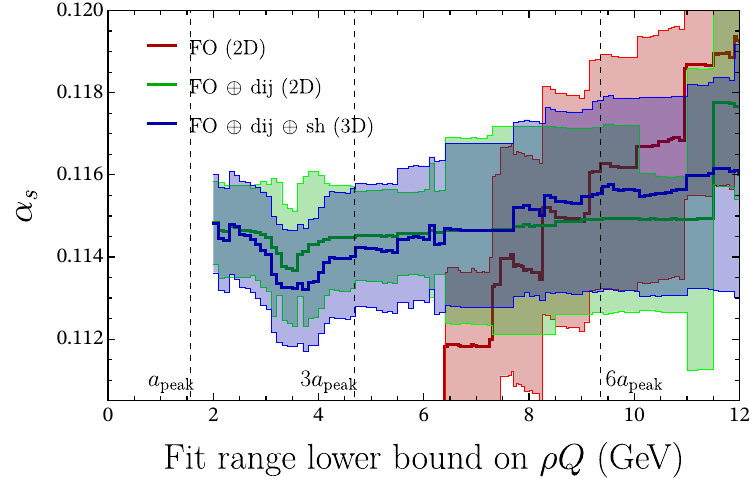}\hfill
\setlength{\unitlength}{0.5087\textwidth}%
\begin{picture}(1,0.6074)
\put(0,0){\includegraphics[height=0.309\textwidth]{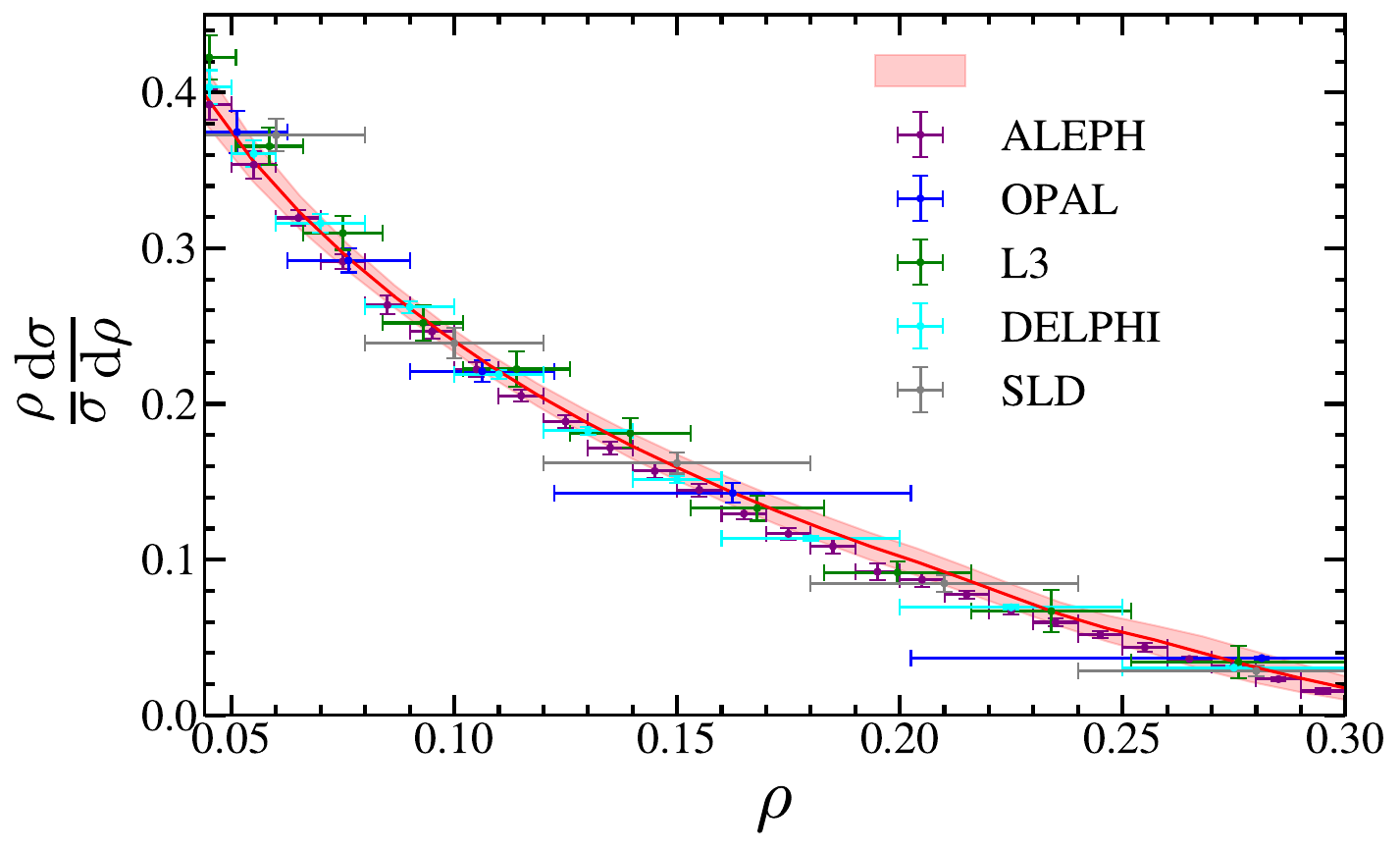}}
\put(0.705,0.527){\scriptsize theory}
\end{picture}}
\caption{HJM fit~\cite{Benitez:2025vsp}. Left: $\asmz$ for fit ranges
$a/Q\le\rho\le 0.3$ as a function of $a$, for 2D fits ($\as$, $\Omega_1^\rho$)
at fixed order (FO) and FO with dijet resummation (dij), and a 3D fit that
adds shoulder resummation (sh) and $\Theta_1$. Dashed lines mark multiples of
$a_{\rm peak}$. Right: best-fit theory prediction (red band) against data at
$Q=91.2\,$GeV.}
\label{fig:hjm}
\end{figure}

In the dijet region, the HJM distribution is obtained by marginalizing the
dihemisphere mass distribution,
\begin{equation}
\frac{\rd\sigma}{\rd\rho} = 2Q^2\!\int_0^{Q^2\rho}\!\rd s\,
\frac{\rd^2\sigma}{\rd s_1\, \rd s_2}\bigl(s_1=Q^2\rho,\, s_2=s\bigr)\,,
\end{equation}
whose factorization is two-dimensional. As for thrust, dijet resummation is
known at N$^3$LL$'$~\cite{Hoang:2025uaa}. Hadronization is described by a 2D
shape function, whose first moment $\Omega_{1,0}\equiv\Omega_1^\rho$ governs
the tail OPE, with the same R-gap renormalon subtraction as thrust.
Dijet, shoulder and fixed-order results are combined as
\mbox{$\rd\hat\sigma = \bigl[\rd\hat\sigma_{\rm dij}-\rd\hat\sigma_{\rm dij}^{\rm sing}\bigr]
+ \bigl[\rd\hat\sigma_{\rm sh}-\rd\hat\sigma_{\rm sh}^{\rm sing}\bigr]
+ \rd\sigma_{\rm FO}$}, where the power correction $\Theta_1$ in the trijet region is included, which
permits fitting up to $\rho=0.3$. As shown in
Fig.~\ref{fig:hjm}, the strong fit-range dependence of fixed-order fits is
removed by dijet resummation. Averaging over lower bounds $\rho Q\in
[3,6]\,a_{\rm peak}$, with $a_{\rm peak}=1.56\,$GeV, and using a theory
covariance matrix, one finds~\cite{Benitez:2025vsp}
\begin{equation}
\asmz = 0.1148^{+0.0015}_{-0.0022}\,,\qquad
\Omega_1^\rho = 0.61\pm0.08\,{\rm GeV}\,,
\end{equation}
and $\Theta_1 = -0.46\pm0.17\,$GeV, with $\chi^2/{\rm dof}=1.04$, compatible with thrust and C-parameter. A
negative power correction in the trijet region is found if and only if
shoulder resummation is included.

\section{Summary and outlook}

Despite careful EFT-based reanalyses, including a conservative treatment of three-jet
power corrections, thrust and HJM still give low values, $\asmz = 0.1136 \pm
0.0012$ and $0.1148^{+0.0015}_{-0.0022}$. Low values are also found in some lattice QCD determinations from the
static energy, such as $\asmz = 0.1170\pm
0.0009$~\cite{Mena-Valle:2025hky} and $0.1164\pm
0.0009$~\cite{Bazavov:2019qoo}, although other analyses of the same
observable find $0.1181 \pm 0.0009$~\cite{Ayala:2020odx}. Ongoing
reanalyses of archived LEP data~\cite{Electron-PositronAlliance:2025hze,
Electron-PositronAlliance:2025nbl,Zhang:2025nlf} and the work of the new task
force~\cite{Badea:2026ntr} will shed further light on $\as$ from event
shapes.

\section*{Acknowledgments}
{\scriptsize\noindent
This work was supported in part by the Spanish MICIU/AEI/\allowbreak 10.13039/\allowbreak 501100011033
grant No.~PID2025-\allowbreak 171348NB-I00 and the JCyL grant SA091P24 under program~EDU/841/2024.\par}

{\footnotesize
\setlength{\itemsep}{0pt}
\bibliographystyle{unsrt}
\bibliography{refs}}

\end{document}